\documentclass[aps,prl,twocolumn,superscriptaddress,nofootinbib]{revtex4-2}

\usepackage{amsmath,amssymb}
\usepackage{slashed}
\usepackage{graphicx}
\usepackage{xcolor}
\usepackage[colorlinks=true,linkcolor=blue,citecolor=blue,urlcolor=blue]{hyperref}

\newcommand{\as}{\alpha_s}
\newcommand{\ep}{\epsilon}
\newcommand{\MSbar}{\overline{\rm MS}}
\newcommand{\dT}{\Delta_T}

\begin{document}

\title{The transversely polarized Drell--Yan process at next-to-next-to-leading order in QCD}

\author{Lucas Palma Conte}
\email{lpalmaconte@unsam.edu.ar} 
\affiliation{International Center for Advanced Studies (ICAS) and Instituto de Ciencias F\'isicas (ICIFI), ECyT-UNSAM, CONICET, Campus Miguelete, 25 de Mayo y Francia, (1650) Buenos Aires, Argentina}
% \todo{add other authors / affiliations}

\author{Daniel de Florian}
\email{deflo@unsam.edu.ar} 
\affiliation{International Center for Advanced Studies (ICAS) and Instituto de Ciencias F\'isicas (ICIFI), ECyT-UNSAM, CONICET, Campus Miguelete, 25 de Mayo y Francia, (1650) Buenos Aires, Argentina}

\author{Gabriel Fernando Volonnino}
\email{gvolonnino@unsam.edu.ar} 
\affiliation{International Center for Advanced Studies (ICAS) and Instituto de Ciencias F\'isicas (ICIFI), ECyT-UNSAM, CONICET, Campus Miguelete, 25 de Mayo y Francia, (1650) Buenos Aires, Argentina}

\begin{abstract}
We present the first calculation of the next-to-next-to-leading order (NNLO) QCD corrections to lepton-pair production in collisions of two transversely polarized hadrons, $p^\uparrow p^\uparrow\to\ell^+\ell^-X$. This process gives direct access to the quark and antiquark transversity distributions, without any fragmentation function involved. The spin-dependent cross section is proportional to $\cos(2\phi)$, with $\phi$ the azimuthal angle of the lepton relative to the spin direction, and therefore vanishes after a naive integration over the lepton phase space. We handle this by means of a covariant projector that isolates the $\cos(2\phi)$ dependence and allows the full phase-space integration in dimensional regularization. Besides the master integrals already known from the unpolarized Drell--Yan process, the projection generates a new class of integrals with lepton-dependent denominators, which we compute by combining $d$-dimensional angular integration, Mellin--Barnes representations and a high-order expansion around threshold. The NNLO corrections are moderate compared with the NLO shift, and the overlap of the NLO and NNLO scale bands indicates improved perturbative stability of the transversely polarized cross section.
\end{abstract}

\maketitle

%======================================================================
\paragraph{Introduction.}
%======================================================================
The transversity distribution $\delta q(x,\mu)\equiv h_1^q(x,\mu)$ is, together with the unpolarized and helicity distributions, one of the three leading-twist parton densities of the nucleon~\cite{Ralston:1979ys,Artru:1989zv,Jaffe:1991kp,Barone:2001sp}. It measures the density of transversely polarized quarks in a transversely polarized nucleon. Being chiral-odd, it has no gluon counterpart at leading twist and it evolves as a pure non-singlet quantity. Its first moment defines the nucleon tensor charge, a quantity of interest also beyond QCD, for example in the search of tensor interactions in $\beta$ decays and in electric-dipole-moment analyses.

Because of its chiral-odd nature, transversity does not appear in inclusive deep-inelastic scattering. Present information comes mainly from semi-inclusive DIS and $e^+e^-$ annihilation, where it enters convoluted with chiral-odd fragmentation functions~\cite{Anselmino:2007fs,Radici:2018iag,Cammarota:2020qcw,Gamberg:2022kdb}, and it is a central topic of the program of the future Electron-Ion Collider~\cite{AbdulKhalek:2021gbh}. The Drell--Yan (DY) process with both hadrons transversely polarized was the first observable proposed to measure transversity~\cite{Ralston:1979ys} and remains the cleanest one: at lowest order the double-spin asymmetry $A_{TT}$ is given directly by the product of the quark and antiquark transversity densities, without any fragmentation function. In $pp$ collisions the asymmetry is limited by the small size of the antiquark transversity, while larger effects are expected with polarized antiprotons~\cite{PAX:2005wdr}; transversely polarized proton beams were part of the RHIC spin program and are also foreseen for NICA-SPD~\cite{Arbuzov:2020cqg}.

The QCD corrections to the transversely polarized DY process have been known at next-to-leading order (NLO) since the 1990s~\cite{Vogelsang:1992jn,Contogouris:1994ws,Martin:1997rz,Martin:1999mg}, together with the two-loop transversity splitting functions required for a consistent NLO analysis~\cite{Vogelsang:1997ak,Hayashigaki:1997dn,Kumano:1997qp}. Threshold resummation~\cite{Shimizu:2005fp} and a fully differential NLO calculation including electroweak bosons~\cite{deFlorian:2017ogw} are also available. In contrast, the unpolarized DY cross section has been known at NNLO for more than thirty years~\cite{Hamberg:1990np,Harlander:2002wh}, also differentially~\cite{Anastasiou:2003ds} and today even at N$^3$LO~\cite{Duhr:2020seh}, and the NNLO corrections for longitudinally polarized beams are known as well~\cite{Ravindran:2003gi}. Since the three-loop transversity splitting functions are now available~\cite{Velizhanin:2012nm,Blumlein:2021enk}, the NNLO partonic cross sections are the only missing ingredient for a complete NNLO description of this process.

The reason for this gap is a technical one. In the unpolarized and longitudinally polarized cases one can integrate inclusively over the lepton momenta, and the calculation reduces to that of the production of a virtual boson. For transverse polarization this is not possible: the spin-dependent part of the cross section depends on the azimuthal angle of the leptons as $\cos(2\phi)$, and it vanishes after the integration over the lepton phase space. The lepton kinematics must then be kept along the whole calculation, which leads to integrals that are not present in the unpolarized case.

In this Letter we present the first calculation of the NNLO QCD corrections to the transversely polarized DY process. We use the covariant projection technique introduced by Mukherjee, Stratmann and Vogelsang~\cite{Mukherjee:2003pf,Mukherjee:2005rw}, which isolates the $\cos(2\phi)$ dependence and allows to integrate over the complete phase space in $d=4-2\ep$ dimensions. We describe the main steps of the calculation and the new integrals that appear, and we present a first phenomenological study. Full analytic and numerical results will be given in a longer publication.

%======================================================================
\paragraph{The transversely polarized Drell--Yan cross section.}
%======================================================================

We consider the neutral-current Drell--Yan process
\begin{equation}
h_1(P_1,S_1)+h_2(P_2,S_2)\to V(q)+X\to\ell^-(l_1)+\ell^+(l_2)+X,
\label{eq:process}
\end{equation}
where $V=\gamma^*,Z$, $q=l_1+l_2$, $Q^2=q^2$, $S=(P_1+P_2)^2$, and $\tau=Q^2/S$. 
%\todo{Charged-current $W^\pm$ exchange does not contribute to the double-transverse spin-dependent cross section in the massless-quark limit because of its purely left-handed quark couplings.} 
The spin vectors are transverse to the beam axis and are taken parallel to each other. We define the spin-dependent cross section $d\dT\sigma\equiv\frac12\left(d\sigma^{\uparrow\uparrow}-d\sigma^{\uparrow\downarrow}\right)$ and integrate it over the rapidity of the lepton pair and over the polar angle of the lepton, keeping only its azimuthal angle $\phi$ with respect to the spin direction in the hadronic center-of-mass frame. In collinear factorization,
\begin{eqnarray}
\frac{d\dT\sigma}{dQ^2\,d\phi}&=&\frac{\alpha^2\cos(2\phi)}{9\,S\,Q^2}\sum_{i,j}\int\frac{dx_1}{x_1}\frac{dx_2}{x_2}
\nonumber\\
&&\times\,\delta f_i(x_1,\mu_F)\,\delta f_j(x_2,\mu_F)\nonumber\\
&&\times\,\dT\omega_{ij}\!\left(z,\frac{Q^2}{\mu_F^2},\frac{Q^2}{\mu_R^2}\right),
\quad z=\frac{\tau}{x_1x_2}\,,
\label{eq:factorization}
\end{eqnarray}
where $\delta f_i$ are the transversity distributions of quarks and antiquarks and $\mu_F$, $\mu_R$ the factorization and renormalization scales.  Equation~\eqref{eq:factorization} is written for photon exchange, with the quark electric charges included in $\dT\omega_{ij}$. The extension to $Z$ exchange and photon--$Z$ interference requires the corresponding vector and axial-vector couplings and propagator factors in each partonic contribution, while the factorization structure remains unchanged \cite{Hamberg:1990np}.
The partonic coefficient functions are expanded as
\begin{equation}
\dT\omega_{ij}=\dT\omega^{(0)}_{ij}+\frac{\as}{\pi}\,\dT\omega^{(1)}_{ij}+\left(\frac{\as}{\pi}\right)^2\dT\omega^{(2)}_{ij}+\ldots,
\label{eq:expansion}
\end{equation}
with $\dT\omega^{(0)}_{q\bar q}=\dT\omega^{(0)}_{\bar q q}=e_q^2\,\delta(1-z)$. At lowest order, and differential in the lepton polar angle $\theta$ in the virtual boson $V$ rest frame, the partonic asymmetry is $\hat a_{TT}=\sin^2\theta\cos(2\phi)/(1+\cos^2\theta)$~\cite{Ralston:1979ys}. The $\phi$ dependence in Eq.~(\ref{eq:factorization}) is exact to all orders.

At leading twist, spin-$1/2$ hadrons have no collinear gluon transversity distribution, so only quark- and antiquark-initiated channels contribute. The $q\bar q$ annihilation channel is already present at Born level and receives, at $\mathcal{O}(\as^2)$, two-loop virtual, one-loop real--virtual (RV), and double-real (RR) corrections. The latter arise from $q\bar q\to\gamma^*gg$ and $q\bar q\to\gamma^*q'\bar q'$, including the additional interference terms when the quark flavours coincide. At the same order, the same-flavour channels $qq\to\gamma^*qq$ and $\bar q\bar q\to\gamma^*\bar q\bar q$ also contribute through interference between amplitudes related by the exchange of identical fermions. For massless quarks, scattering channels with different initial flavours do not contribute to the double-transverse spin-dependent cross section.

%======================================================================
\paragraph{Projection technique.}
%======================================================================
To integrate over the full phase space in $d$ dimensions we use the covariant projector of Ref.~\cite{Mukherjee:2003pf}, adapted to the lepton kinematics,
\begin{equation}
\mathcal{F}(l_1,s_1,s_2)=\frac{s}{\pi\,t\,u}\left[2\,(l_1\cdot s_1)(l_1\cdot s_2)+\frac{t\,u}{s}\,(s_1\cdot s_2)\right],
\label{eq:projector}
\end{equation}
where $s=(p_1+p_2)^2$ is the partonic center-of-mass energy, $p_i=x_iP_i$, $s_i$ the transverse spin vectors of the incoming partons ($s_i^2=-1$, $s_i\cdot p_1=s_i\cdot p_2=0$), and
\begin{equation}
t=(p_1-l_1)^2\,,\qquad u=(p_2-l_1)^2\,.
\end{equation}
Since $tu/s=l_T^2$, the lepton transverse momentum squared with respect to the collision axis, one finds in four dimensions $\mathcal F=\cos(2\phi)/\pi$. Then, writing $d\dT\sigma/d\phi=\cos(2\phi)\,d\dT\bar\sigma$, the integral $\int d\phi\,\mathcal F\,d\dT\sigma/d\phi$ gives exactly $d\dT\bar\sigma$. As $\mathcal F$ is written in terms of Lorentz invariants, the partonic coefficient functions can be obtained from
\begin{equation}
\dT\hat\omega_{ij}\propto\int d\Phi\;\mathcal{F}(l_1,s_1,s_2)\,\overline{|\mathcal{M}_{ij}|^2}(s_1,s_2)\,,
\label{eq:projected}
\end{equation}
where the integral extends over the complete $d$-dimensional phase space of the final state, leptons included.

After evaluating the Dirac traces, $\mathcal F|\mathcal M|^2$ contains scalar products of the spin vectors with the parton and lepton momenta. Decomposing the corresponding vector and tensor angular integrals into a covariant basis built from the metric and the available momenta allows us to eliminate the explicit spin-vector dependence in favour of scalar products among the parton and lepton momenta. For instance, choosing parallel unit spin vectors, $s_1=s_2$, the products involving only the lepton momentum reduce, under the angular integration, to 
\begin{eqnarray}
(s_1\cdot l_1)(s_2\cdot l_1)&\to&\frac{t\,u}{2(1-\ep)\,s}\,,\nonumber\\
(s_1\cdot l_1)^4&\to&\frac{3\,t^2u^2}{4(1-\ep)(2-\ep)\,s^2}\,,
\label{eq:replacements}
\end{eqnarray}
and similar, longer, replacements apply to the products involving the momenta $k_1$, $k_2$ of the emitted partons \cite{Mukherjee:2003pf}. After this step the integrand depends only on scalar products, but the projector leaves an overall factor $1/(tu)$ and, in general, inverse powers of $t$ and $u$. These lepton-dependent denominators are the origin of the new integrals in the calculation.

The Dirac algebra is performed with \textsc{FeynCalc}~\cite{Shtabovenko:2016sxi}. The treatment of $\gamma_5$ is simple in this case: the transverse-spin projector of each incoming parton contributes a structure $\slashed{p}_i\gamma_5\slashed{s}_i$, with an even number of Dirac matrices, and, for massless quarks, a trace containing only one of them vanishes by chirality. The two $\gamma_5$ matrices therefore always appear in the same trace, and with an anticommuting $\gamma_5$ they can be brought together and eliminated using $\gamma_5^2=1$. No traces with Levi-Civita tensors appear, and the problems of $\gamma_5$ in $d$ dimensions~\cite{tHooft:1972tcz,Breitenlohner:1977hr} do not arise.  The two-loop virtual corrections are proportional to the Born term, since for massless quarks the photon vertex has a single form factor, and they are obtained from the two-loop quark form factor~\cite{Gehrmann:2005pd,Gonsalves:1983nq,Kramer:1986sg,Matsuura:1988sm}.

%======================================================================
\paragraph{Phase space and master integrals.}
%======================================================================

For the RR contributions, $i(p_1)+j(p_2)\to V(q)+a(k_1)+b(k_2)$, with incoming (anti)quarks $i,j$ and final-state gluons or (anti)quarks $a,b$, the four-body phase space factorizes as \begin{equation} 
d\Phi_4=\frac{dQ^2}{2\pi}\,d\Phi_3(p_1+p_2;q,k_1,k_2)\,d\Phi_2(q;l_1,l_2)\,, \label{eq:PS} 
\end{equation} 
where $d\Phi_3\equiv d\Phi_H$ is the hadronic three-body phase space, which we parametrize as in Ref.~\cite{Matsuura:1988sm}, and $d\Phi_2\equiv d\Phi_L$ is the leptonic phase space for the decay $V(q)\to\ell^-(l_1)+\ell^+(l_2)$.
We reduce the resulting integrals to master integrals using integration-by-parts identities with \textsc{FIRE7}~\cite{Smirnov:2025fire7}. For the treatment of the on-shell delta functions and the invariant-mass constraint $\delta(q^2-Q^2)$, we employ reverse unitarity, representing them as cut propagators. In addition to the usual denominators of the unpolarized case, built from $t_i=(p_1-k_i)^2$, $u_i=(p_2-k_i)^2$, $(p_1-k_1-k_2)^2$, $(p_2-k_1-k_2)^2$, $(k_1+k_2)^2$, $(p_1+p_2-k_1)^2$ and $(p_1+p_2-k_2)^2$, the masters now contain the leptonic invariants $t$ and $u$. The masters without lepton denominators are those of the unpolarized and longitudinally polarized calculations, and we take them from Ref.~\cite{Anastasiou:2012kq}. The new ones contain $1/t$, $1/u$ or $1/(tu)$; a typical example is
\begin{equation}
I=\int d\Phi_H\,d\Phi_L\;\frac{1}{t_1\,u_1\,t_2\,u_2\;t\,u}\,.
\label{eq:master}
\end{equation}

Since $t$ and $u$ only depend on the lepton angles through $p_1\cdot l_1$ and $p_2\cdot l_1$, we perform first the leptonic integration. In the $V(q)$ rest frame $t$ and $u$ are linear functions of $\cos\theta$ and $\sin\theta\cos\phi$, with coefficients that depend on the hadronic invariants $p_1\cdot q$ and $p_2\cdot q$. The leptonic integrals are therefore angular integrals of the type introduced by van Neerven~\cite{vanNeerven:1985xr}, with two massless denominators, for which closed expressions in $d$ dimensions in terms of hypergeometric functions are known~\cite{Somogyi:2011ir,Lyubovitskij:2021ges}. For Eq.~\eqref{eq:master} we obtain
\begin{equation}
I=C(\ep)\int d\Phi_H\;\frac{F\!\left(p_1\cdot q,\,p_2\cdot q;\,\ep\right)}{t_1\,u_1\,t_2\,u_2}\,,
\end{equation}
where $F$ is expressed in terms of a Gauss hypergeometric function ${}_2F_1$. The leptonic angular integration produces an explicit $1/\ep$ pole, originating from configurations in which the lepton becomes collinear to either incoming parton, where the projector-induced factor $1/(tu)$ is singular. This unphysical projector-induced singularity must cancel in the complete projected result.

We first perform the hadronic angular integrations analytically using the methods of Refs.~\cite{Somogyi:2011ir,Lyubovitskij:2021ges}. This leaves two phase-space integrations, whose integrands contain Gauss hypergeometric functions with $\ep$-dependent parameters and algebraic factors with $\ep$-dependent exponents. For each master integral, we factor out $(1-z)^{-1-4\ep}$. This endpoint factor is kept unexpanded in $\ep$ while the remainder is evaluated.

To perform the two remaining integrations, we introduce Mellin--Barnes (MB) representations for the hypergeometric functions, such as
\begin{eqnarray}
{}_2F_1(a,b;c;h)&=&\frac{\Gamma(c)}{\Gamma(a)\Gamma(b)}\int_{-i\infty}^{i\infty}\frac{dw}{2\pi i}\,(-h)^w
\nonumber\\
&&\times\,\frac{\Gamma(a+w)\Gamma(b+w)\Gamma(-w)}{\Gamma(c+w)}\,,
\end{eqnarray}
with a contour separating the poles of $\Gamma(-w)$ from those of $\Gamma(a+w)$ and $\Gamma(b+w)$. After inserting these representations, we perform the hadronic integrations analytically, obtaining MB contour integrals. These are simplified, where possible, using \textsc{barnesroutines}. We subsequently use \textsc{MB}~\cite{Czakon:2005rk} and \textsc{MBresolve}~\cite{Smirnov:2009up} to resolve the singularities in $\ep$ and obtain the Laurent expansion around $\ep=0$. The contour integrals defining the expansion coefficients are evaluated numerically with \textsc{MB}, following the strategy employed for Higgs production in Refs.~\cite{Anastasiou:2013srw,Anastasiou:2015yha}.

Finally, the singularity at the soft endpoint $z=1$ is treated by expanding the previously extracted factor in distributions,
\begin{equation}
(1-z)^{-1-4\ep}
=-\frac{\delta(1-z)}{4\ep}
+\sum_{n=0}^{\infty}\frac{(-4\ep)^n}{n!}
\left[\frac{\ln^n(1-z)}{1-z}\right]_+\,.
\end{equation}

We also use a threshold expansion around $z=1$, following the approach of Ref.~\cite{Harlander:2002wh}. This method is used to compute the master integrals containing the denominators $(p_1+p_2-k_1)^2$ or $(p_1+p_2-k_2)^2$ and provides an independent check of the MB evaluation. The integrands, including the phase-space measure, are expanded in powers of $1-z$ before integration, retaining the full $\ep$ dependence of each term. At fixed $\ep$, the expansion takes the form
\begin{equation}
M_k(z,\ep)\simeq
(1-z)^{\alpha_k-4\ep}
\sum_{n=0}^{N_{\max}}a_n^{(k)}(\ep)\,(1-z)^n\,,
\label{eq:soft}
\end{equation}
where $\alpha_k$ denotes the leading integer power for the corresponding master integral. The coefficients $a_n^{(k)}(\ep)$ are obtained by integrating each term analytically. Their Laurent expansion, together with that of $(1-z)^{-4\ep}$, generates powers of $\ln(1-z)$. Singular endpoint factors are treated using the distributional prescription described above. For the integrals also evaluated using MB representations, we compare successive truncations with the numerical MB results. In the kinematic region tested, good agreement is observed for $N_{\max}\geq 7$.

For the RV contributions, $q(p_1)+\bar q(p_2)\to V(q)+g(k)$, the three-body phase space factorizes as
\begin{equation}
d\Phi_3=\frac{dQ^2}{2\pi}\,
d\Phi_2(p_1+p_2;q,k)\,d\Phi_2(q;l_1,l_2)\,.
\end{equation}
The master integrals without leptonic denominators are taken from the unpolarized and longitudinally polarized calculations of Ref.~\cite{Anastasiou:2012kq}. We computed the additional master integrals involving the leptonic invariants $t$ and $u$ analytically.
%======================================================================
\paragraph{Renormalization, mass factorization and checks.}
%======================================================================
We first combine the double-real, real--virtual and double-virtual contributions. We then perform UV renormalization of $\as$ in the $\MSbar$ scheme and remove the remaining initial-state collinear singularities by mass factorization, using the transversity splitting functions at one~\cite{Artru:1989zv} and two loops~\cite{Vogelsang:1997ak,Hayashigaki:1997dn,Kumano:1997qp}. With the corresponding counterterms included, all poles in $\ep$ cancel in the partonic coefficient functions, including the spurious poles arising from the leptonic angular integrations. \footnote{For the numerically evaluated contributions, the residual pole coefficients are smaller in absolute value than $0.1\%$ of the magnitude of the finite contribution. For the contributions obtained through the threshold expansion, we verify the pole cancellation order by order in $1-z$.} This cancellation provides a non-trivial check of the calculation. We also reproduce the known NLO result for transversity~\cite{Vogelsang:1992jn,Contogouris:1994ws} and the full NNLO result for the unpolarized case in the channels of interest~\cite{Matsuura:1988sm,Hamberg:1990np,Harlander:2002wh}. As a further check, we verify that the soft-virtual part of $\dT\omega^{(2)}_{q\bar q}$, consisting of the terms proportional to $\delta(1-z)$ and to the distributions $[\ln^k(1-z)/(1-z)]_+$, coincides with its unpolarized counterpart after normalization to the respective Born terms. This agreement follows from the spin independence of soft-gluon emission and the proportionality of the virtual corrections to the Born term.

The results for the $q\bar q$, $qq$ and $\bar q\bar q$ channels can be written as
\begin{eqnarray}
\dT\omega^{(2)}_{q\bar q}
&=& e_q^2 \Big[C_F^2\,\omega_F
+C_FC_A\,\omega_A
+C_Fn_fT_R\,\omega_f\Big]
\nonumber\\
&&{}+C_FT_R\left(\sum_{q'}e_{q'}^2\right)\omega_R\,.
\\[1ex]
\dT\omega^{(2)}_{qq}
&=& \dT\omega^{(2)}_{\bar q\bar q}
\nonumber = e_q^2   \,C_F\left(C_F-\frac{C_A}{2}\right)
\omega_{qq}\,.
\end{eqnarray}
where $\omega_F$, $\omega_A$, $\omega_f$, $\omega_R$ and $\omega_{qq}$ denote the coefficient functions associated with the corresponding color and charge structures, and the sum over $q'$ runs over the active final-state quark flavors. The functions $\omega_F$, $\omega_A$ and $\omega_f$ contain both soft--virtual and regular contributions in $z$, whereas $\omega_R$ and $\omega_{qq}$ contain only regular contributions. These expressions refer to photon exchange. The extension to $Z$ exchange and photon--$Z$ interference is obtained by including the corresponding vector and axial-vector coupling factors for each contribution \cite{Hamberg:1990np}. 

The soft--virtual part is given analytically, and a large fraction of the regular part is analytic as well. This includes all contributions from the two-loop virtual and one-loop real--virtual corrections. Most of the double-real master integrals are also computed analytically, while only a small subset involving leptonic denominators is evaluated semi-numerically, either through Mellin--Barnes representations or using the high-order threshold expansion in Eq.~\eqref{eq:soft}.

%======================================================================
\paragraph{Phenomenology.}
%======================================================================
% \todo{Section to be written. Suggested content:
% (i) inputs: transversity sets (e.g.\ scenarios saturating Soffer's bound, as in Refs.~\cite{Martin:1997rz,deFlorian:2017ogw}, or recent extractions~\cite{Radici:2018iag,Gamberg:2022kdb}), NNLO evolution with the three-loop kernels~\cite{Velizhanin:2012nm,Blumlein:2021enk};
% (ii) kinematics: RHIC, NICA-SPD, fixed target and $\bar p p$~\cite{PAX:2005wdr};
% (iii) $K$ factors for $d\dT\sigma/dQ^2d\phi$ at NLO and NNLO and comparison with the unpolarized ones;
% (iv) scale dependence (bands) at LO/NLO/NNLO;
% (v) perturbative stability of $A_{TT}$;
% (vi) one or two figures.}

We investigate the impact of QCD corrections on the transversely polarized Drell--Yan cross section $d\dT\sigma/(dQ^2\,d\phi)$ in proton--proton collisions at $\sqrt{S}=500~\mathrm{GeV}$, including virtual-photon and $Z$-boson exchange as well as their interference. The cross section is evaluated at $\phi=0$.
We consider both transversity PDF scenarios of Ref.~\cite{deFlorian:2017ogw}: the \textit{maximally saturated} and \textit{transversity--helicity} scenarios. The former saturates the Soffer bound with a positive sign for quarks and antiquarks at the initial scale $Q_0=1~\mathrm{GeV}$, using the unpolarized MSTW PDFs~\cite{Martin:2009iq} and helicity DSSV14 PDFs~\cite{deFlorian:2014yva} as input. The latter sets the quark and antiquark transversity distributions equal to their DSSV14 helicity counterparts at the same initial scale. In both scenarios, the distributions are subsequently evolved at NLO, since NNLO transversity evolution is not yet implemented in the code used here. To isolate the impact of higher-order corrections to the partonic coefficient functions, we use the same PDFs and the same running coupling $\alpha_s$ in the LO, NLO, and NNLO calculations. The differences between these results therefore arise solely from the perturbative truncation of the coefficient functions.

\begin{figure}[htbp]
    \centering
    \includegraphics[width=0.49\textwidth]{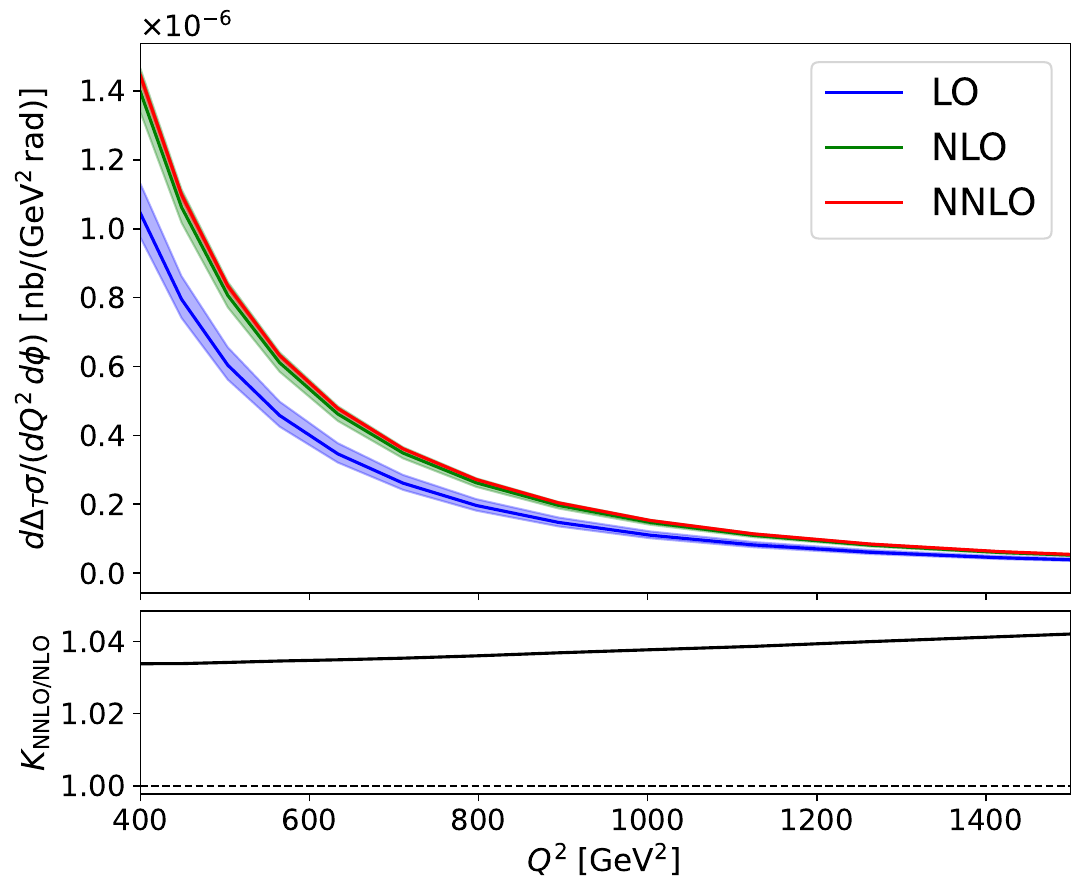}
    \caption{Transversely polarized Drell--Yan production in proton--proton collisions at $\sqrt{S}=500~\mathrm{GeV}$, evaluated at $\phi=0$, using transversity PDFs from the \textit{maximally saturated} scenario. The blue, red and green curves show the predictions truncated at LO, NLO and NNLO, respectively. The lower panel shows the corresponding $K$-factors. Central predictions correspond to $\mu_F=\mu_R=Q$. Shaded bands indicate the scale uncertainty estimated using the standard seven-point variation.
    }
    \label{fig:DY-transversity-orders-5001}
\end{figure}

\begin{figure}[htbp]
    \centering
    \includegraphics[width=0.49\textwidth]{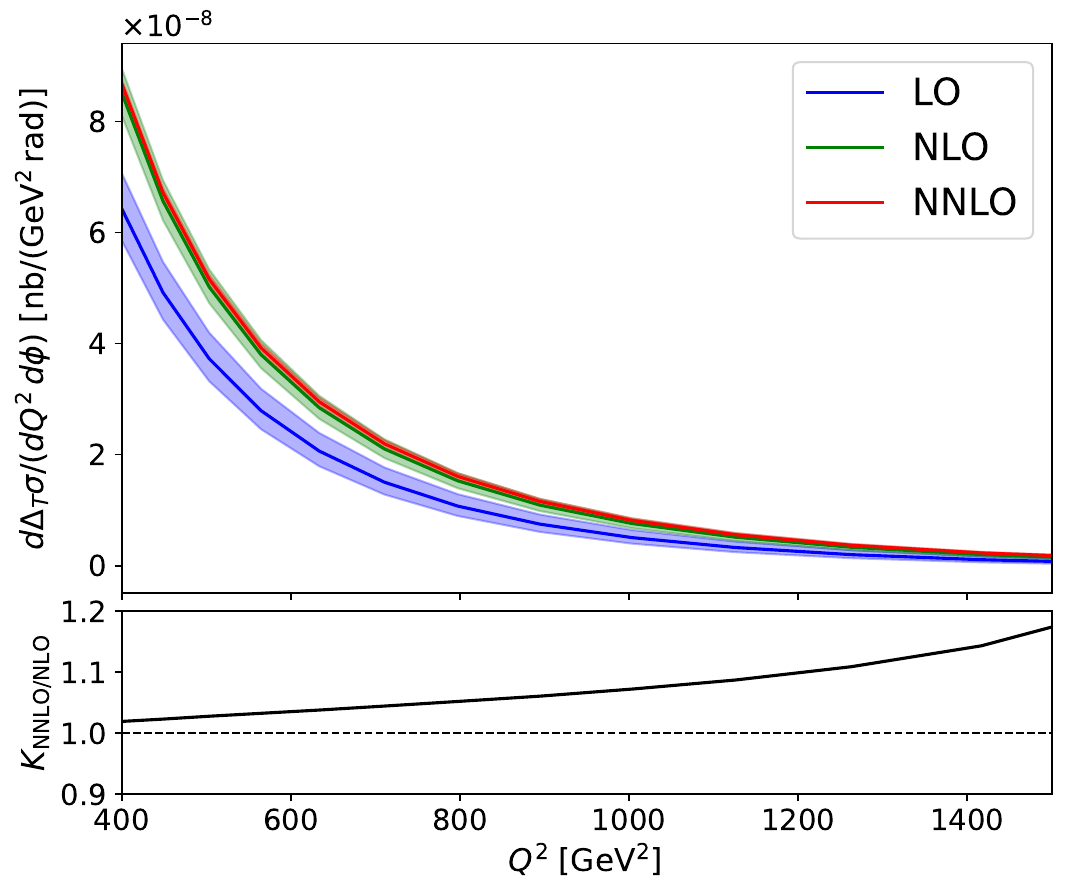}
    \caption{
    Same as Fig.~\ref{fig:DY-transversity-orders-5001}, but using the \textit{transversity--helicity} scenario for the PDFs.
    }
    \label{fig:DY-transversity-orders-5002}
\end{figure}

Figures~\ref{fig:DY-transversity-orders-5001} and~\ref{fig:DY-transversity-orders-5002} show the resulting $Q^2$ spectra for the \textit{maximally saturated} and \textit{transversity--helicity} PDF scenarios, respectively. The lower panel of each figure shows the corresponding $K$-factors. Central predictions correspond to $\mu_F=\mu_R=Q$, while the shaded bands indicate the residual factorization and renormalization scale dependence estimated using the standard seven-point variation. PDF uncertainties are not included in the bands.

The NLO corrections substantially enhance the cross section relative to the Born prediction. Over much of the displayed range, this shift lies outside the LO scale band. Such a lack of overlap is a familiar feature of perturbative predictions: scale variation at LO need not anticipate the size of the first QCD correction. In Drell--Yan production, the Born coefficient is independent of $\alpha_s$, and its scale dependence therefore arises only through the PDFs and the factorization scale.

The transition from NLO to NNLO is more moderate, and the corresponding scale bands overlap in the kinematic regions shown. This pattern indicates improved perturbative stability of the cross section beyond NLO, while retaining a non-negligible effect from the NNLO corrections. The overlap provides a useful consistency check of the perturbative expansion. Consistently, the NNLO/NLO $K$-factor is  below the 10\% level for most of the $Q^2$ range and $\sqrt{S}$ examined here.

%======================================================================
\paragraph{Conclusions.}
%======================================================================
We have computed the NNLO QCD corrections to the Drell--Yan process with two transversely polarized hadrons, closing the gap with the unpolarized and longitudinally polarized cases. The main difficulty, the azimuthal dependence of the spin-dependent cross section on the lepton kinematics, was addressed with a covariant projector that allows the complete phase-space integration in dimensional regularization. The new master integrals involving leptonic denominators were computed by first performing the leptonic angular integration in $d$ dimensions and then evaluating the remaining integrals using Mellin--Barnes representations or a high-order threshold expansion.  The phenomenological results show moderate NNLO corrections and overlapping NLO and NNLO scale bands. This pattern indicates improved perturbative stability of the cross section in the kinematic regions considered. Together with the three-loop transversity splitting functions, our results allow for NNLO analyses of transversity in hadronic collisions. The same strategy can be applied to other observables with transverse polarization where the dependence on final-state angles has to be kept.

\begin{acknowledgments}
We thank Werner Vogelsang for valuable and insightful discussions. This work was primarily supported by CONICET, Argentina’s main scientific and technological research institution, which is facing severe funding cuts imposed by the current Argentine government. We hope that this situation improves soon.
\end{acknowledgments}

\bibliography{biblio}

\end{document}